    \documentclass[%
 reprint,
 amsmath,amssymb,groupedaddress,superscriptaddress,
 prl,longbibliography,floatfix,
]{revtex4-2}

\usepackage[normalem]{ulem}
\usepackage[T1]{fontenc}
\usepackage{lmodern}
\usepackage{graphicx}%
\usepackage{dcolumn}
\usepackage{bm}%
\usepackage[dvipsnames]{xcolor}
\usepackage{amsmath}

\usepackage{upgreek}
\usepackage{chemformula}
\usepackage{soul}
\usepackage{xr-hyper}
\usepackage[colorlinks,citecolor=black,linkcolor=black,urlcolor=black]{hyperref}
\usepackage{dsfont}
\usepackage{placeins}

\hypersetup{
    colorlinks,
    linkcolor= [rgb]{0.1804,0.1882,0.5725},
    citecolor=[rgb]{0.1804,0.1882,0.5725},
    urlcolor=[rgb]{0.1804,0.1882,0.5725}
}

\renewcommand{\sout}[1]{}
\colorlet{red}{black}

\usepackage{ragged2e}

\usepackage{caption}
\DeclareCaptionFormat{my}{{\bf#1#2} \justifying #3}
\begin{document}

\title{Hybridized electronic states in TMD heterobilayers revealed by van der Waals tunneling spectroscopy}

\author{Karolina\,\L{}empicka-Mirek}
\email{klempicka@ethz.ch}
\affiliation{Photonics Laboratory, ETH Zurich, Zurich, Switzerland}
\author{Jonas D.\,Ziegler}
\affiliation{Photonics Laboratory, ETH Zurich, Zurich, Switzerland}
\affiliation{Institut für Quantenmaterie, Universität Ulm, Ulm, Deutschland}
\author{Jiang\,Cao}
\affiliation{Integrated Systems Laboratory, ETH Zurich, Zurich, Switzerland}
\author{Nicolas\,Vetsch}
\affiliation{Integrated Systems Laboratory, ETH Zurich, Zurich, Switzerland}
\author{Shengyu\,Shan}
\affiliation{Photonics Laboratory, ETH Zurich, Zurich, Switzerland}
\author{Yang~\,Xu}
\affiliation{Photonics Laboratory, ETH Zurich, Zurich, Switzerland}
\author{Mauro\,Dossena}
\affiliation{Integrated Systems Laboratory, ETH Zurich, Zurich, Switzerland}
\author{Takashi\,Taniguchi}
\affiliation{Research Center for Materials Nanoarchitectonics, National Institute for Materials Science,  1-1 Namiki, Tsukuba 305-0044, Japan}
\author{Kenji\,Watanabe}
\affiliation{Research Center for Electronic and Optical Materials, National Institute for Materials Science, 1-1 Namiki, Tsukuba 305-0044, Japan}
\author{Mathieu\,Luisier}
\affiliation{Integrated Systems Laboratory, ETH Zurich, Zurich, Switzerland}
\author{Lukas\,Novotny}
\email{lnovotny@ethz.ch}
\affiliation{Photonics Laboratory, ETH Zurich, Zurich, Switzerland}

\begin{abstract}
The electronic band structure is the critical characteristic of crystalline materials, determining their electrical and optical properties. Experimental investigations of electronic energy states are essential for both advancing materials science and driving technological innovation.Here, we introduce van der Waals tunneling spectroscopy as a method for probing the intrinsic electronic band structure of transition metal dichalcogenide heterobilayers. Using vertical Au/hBN/graphene tunnel junctions, we resolve multiple features in the differential conductance of TMD bilayers. For WS$_{2}$/MoS$_{2}$, comparison of the sequence and relative spacing of the measured features with the valley-resolved density of states calculated by density functional theory supports assignments to electronic states near $\Gamma$, K, M, and Q. In particular, the two prominent positive-bias resonances are consistent with interlayer hybridized valence states near $\Gamma$. The TMD bilayer sits on the grounded graphene electrode, outside the hBN tunnel barrier, allowing its electronic states to be probed without a separate electrostatic gate or applying an electric field. The signatures persist up to room temperature and across multiple material combinations, demonstrating the versatility of our approach.
\end{abstract}

\maketitle

\subsection{Introduction}

The intrinsic optical and electrical profiles of matter are fundamentally governed by its electronic band structure. By mapping the allowed electronic energy states of a material and its crystal momentum, the band structure provides the essential microscopic framework governing macroscopic phenomena, ranging from charge transport dynamics to light-matter interactions. Accurate experimental determination of the electronic band structure is therefore essential for understanding and engineering the properties of low-dimensional materials, particularly van der Waals heterostructures~\cite{Rasmussen2015,SilvaGuilln2016,Debbichi2014,Kumar2013,Zhang2024}. In atomically thin transition metal dichalcogenide (TMD) systems, the electronic structure underpins a broad range of phenomena beyond the optical response, including interlayer hybridization~\cite{RuizTijerina2019}, valley physics~\cite{Kamath2025}, excitonic effects~\cite{Wang2018} and charge transfer~\cite{Zhang2021}, which are central to applications in optoelectronics and quantum technologies~\cite{Gong2017,Pal2022}. Access to band extrema~\cite{Rasmussen2015,Dias2018}, valley positions~\cite{Xiao2012,Manzeli2017}, and high-symmetry points~\cite{Wilson1969,Zhang2024} is therefore a key requirement to design device architectures with targeted electronic and optical functionality. This need is especially pronounced in TMD heterobilayers~\cite{Dange2025}, where band alignment and interlayer coupling can strongly reshape the electronic structure compared to the constituent monolayers~\cite{Terrones2013}.

To bridge these landscapes, state-of-the-art techniques such as angle-resolved photoemission spectroscopy (ARPES) have proven exceptionally effective in directly resolving electronic dispersion in momentum space, but demand highly complex experiments~\cite{Li2023,Lee2021}. Conversely, when transitioning to local probes like scanning tunneling microscopy (STM), which offers the unparalleled advantage of atomic-scale spatial resolution, investigating the intrinsic band structure becomes significantly hard~\cite{Jeong2019,Zhou2024,Nieken2022}. The required strong local electric fields inevitably cause band bending and alter the underlying quantum states~\cite{Efetov2010,Zhang2009}. This issue is particularly limiting in the case of encapsulated or device-integrated heterostructures, where experimental access to intrinsic electronic properties is challenging. These constraints highlight the need for alternative approaches that allow band structure information to be obtained under simpler conditions and with minimal perturbation to the system.

\begin{figure*}[t]
		\centering
		\includegraphics[width=.7\textwidth]{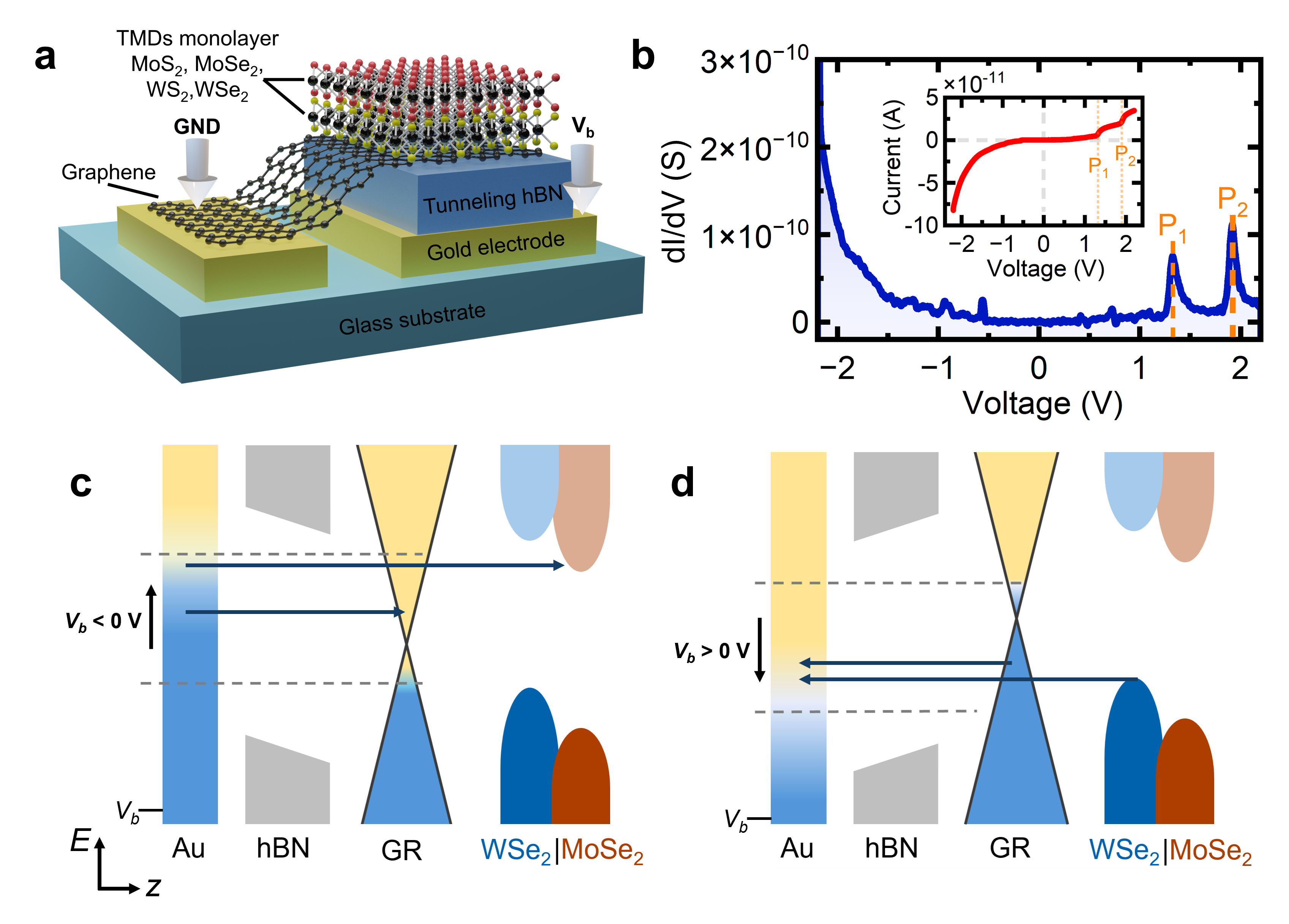}
		\caption {\textbf{Van der Waals tunneling spectroscopy} (a) Schematic of the sample investigated in this work together with the measurement setup based on a probe station, where the graphene electrode was grounded and a bias voltage was applied to the gold electrode. The entire sample was covered with a thick (50\,nm) hBN encapsulation layer (not shown in the figure). (b) Low-temperature (5\,K) current-voltage (I-V, blue) and differential conductance (dI/dV, red) curves for a tunnel junction with two monolayers: MoSe$_{2}$/WSe$_{2}$. Band alignment of TMD$_{1}$(MoSe$_{2}$)/TMD$_{2}$(WSe$_{2}$)/GR/hBN/Au device with (c) negative and (d) positive applied voltage.}
\label{rys:FIG1}
 \end{figure*}
 
In this work, we introduce van der Waals tunneling spectroscopy as a method for probing the electronic band structure of TMD bilayers. The approach is based on vertical Au/hBN/graphene tunneling junctions, in which different combinations of two TMD monolayers are placed outside the main tunneling pathway~\cite{Wang2023,Ziegler2025,Dorey2025}. We show that standard current–voltage measurements, together with differential conductance analysis (dI/dV), reveal well-defined spectral features that can be associated with band extrema and high-symmetry points in the Brillouin zone of the hybridized electronic structure. These conductance features are observed without a separate electrostatic gate or an applied field to the TMD layers. The method is demonstrated across different material combinations, highlighting its general applicability to a range of TMD bilayers.
Beyond tunneling spectroscopy, the same device architecture enables optical readout of interlayer processes. In contrast to previous studies where electroluminescence in similar TMD-based tunneling structures typically required ultrathin hBN barriers (on the order of 2\,nm)~\cite{Wang2023} to achieve sufficiently high tunneling currents for light emission, we observe clear electroluminescence signatures in devices with comparatively thicker hBN barriers (3.5\,nm). Notably, electroluminescence emerges within the same bias regime where pronounced resonant features are observed in the dI/dV spectra. We assign this excitation to the energy transfer of tunneling electrons to excitons, whereas we cannot exclude carrier injection into the TMD followed by radiative recombination. The coexistence of these electrical and optical signatures within a single device highlights the multifunctional character of the platform and its capability to access complementary aspects of the electronic and excitonic structure.

\subsection{Tunneling transport mechanism for bilayers}

Figure~\ref{rys:FIG1} illustrates the experimental setup for vertical tunneling spectroscopy together with the transport characteristics of the vertical Au/hBN/graphene/2~ML (monolayers) of TMD heterostructure. The device architecture and measurement geometry are shown schematically in Figure~\ref{rys:FIG1}a. 
Two TMD monolayers (MoS$_{2}$, MoSe$_{2}$, WS$_{2}$, WSe$_{2}$) with negligible twist angle ($<1^{\circ}$) are stacked on a  graphene - gold tunneling junction with a thin hBN tunneling barrier ($\approx$3-4\,nm) in between. In the notation TMD$_{1}$/TMD$_{2}$, TMD$_{2}$ denotes the layer adjacent to graphene and TMD$_{1}$ denotes the outer layer. The graphene layer is kept at ground potential and the bias voltage $V_{b}$ is applied to the Au electrode. The entire stack is encapsulated in approximately 50\,nm of hBN, enhancing environmental stability and protecting the heterostructure. Charge transport in this configuration occurs via vertical quantum tunneling through the insulating hBN barrier between the gold contact and the graphene/TMD system.

\begin{figure*}[ht]
 		\centering
 		\includegraphics[width=.85\textwidth]{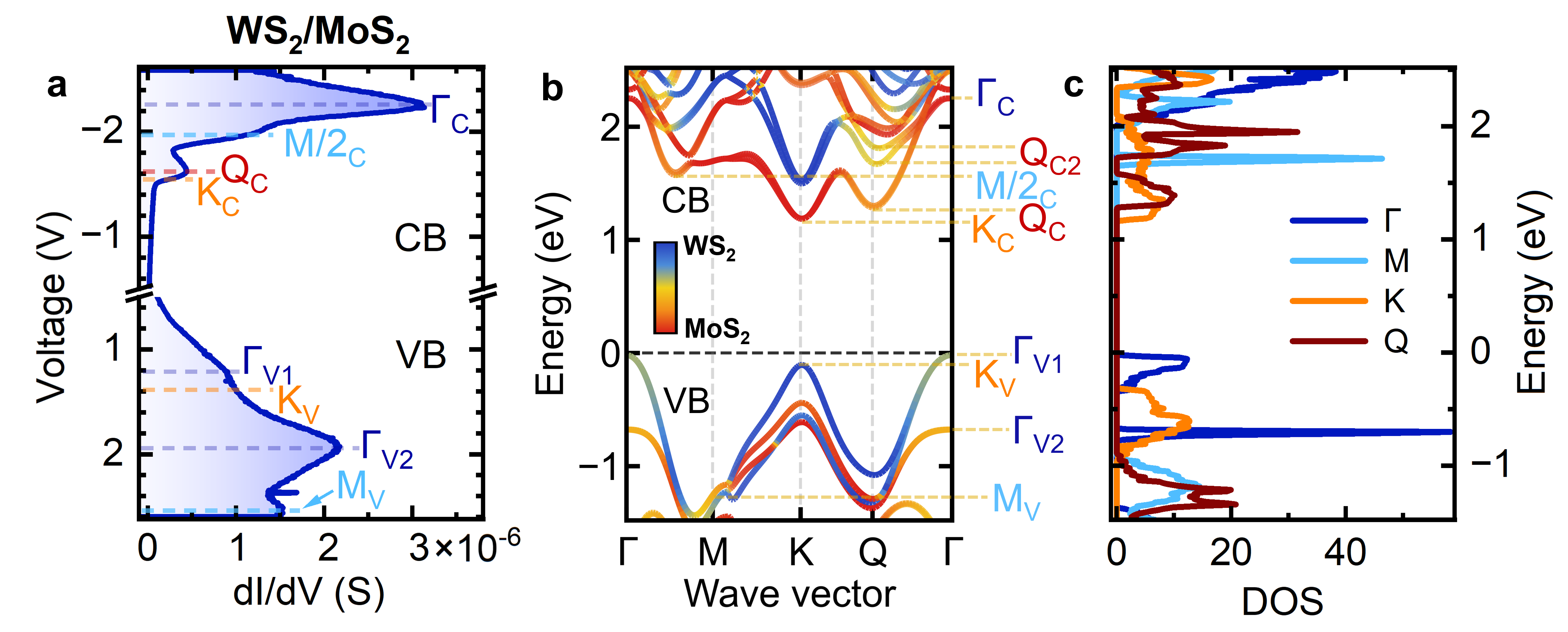}
 		\caption {\textbf{Working principle} (a) Experimental results on differential conductance (dI/dV) at 5~K for WS$_{2}$/MoS$_{2}$ heterobilayer with marked extrema corresponding to the valence and conduction band features. (b) DFT-calculated band structure of hybridized states in the WS$_{2}$/MoS$_{2}$ heterobilayer. The color scale shows the relative layer contributions to each calculated state. Blue indicates predominantly WS$_{2}$ character, red indicates predominantly MoS$_{2}$ character, and intermediate colors indicate contributions from both layers and highlight the hybridization. In the measured junction, MoS$_{2}$ is adjacent to graphene and WS$_{2}$ is the outer TMD layer. The label $Q_{C2}$ denotes the higher-lying conduction-band branch near $Q$. (c) Calculated DOS vs. energy for specific momentum points, indicated by color: $\Gamma$ (dark blue), M (light blue), K (orange), Q (dark red).}
 \label{rys:FIG2}
 \end{figure*}
 
An exemplary low-temperature (5~K) current-voltage characteristics together with the corresponding differential conductance for a MoSe$_{2}$/WSe$_{2}$ heterobilayer are presented in Figure~\ref{rys:FIG1}b. 
The measured $I$-$V$ characteristics are strongly nonlinear, with a steep increase in current magnitude at larger absolute bias. This behavior is consistent with tunneling through the hBN barrier. Additional $I$-$V$ characteristics for the MoSe$_{2}$/WSe$_{2}$, MoSe$_{2}$/MoSe$_{2}$, and WS$_{2}$/MoS$_{2}$ junctions are shown in Figure~S1 of the Supporting Information. The dI/dV spectrum exhibits resonant features at positive bias (P$_{1}$ and P$_{2}$), indicating enhanced tunneling at specific voltages. These resonances will be examined in greater detail in the following sections for multiple different heterostructures, enabling a more precise identification of their microscopic origin. In contrast to previous studies on monolayer TMDs \cite{Wang2023}, the observed features do not directly coincide with the respective exciton energies and are therefore, particularly around the $\Gamma$ valley (see Figure~S12 in the Supporting Information).

The corresponding band alignment and tunneling processes are illustrated schematically in Figure~\ref{rys:FIG1}c,d. The MoSe$_{2}$ and WSe$_{2}$ bands are represented in blue and brown, respectively, while the different color intensities distinguish occupied and unoccupied states, with darker and lighter shades indicating the respective states depending on the applied bias. Under negative bias ($V_{b}<0$) (Figure~\ref{rys:FIG1}c), the electrochemical potential of Au is pushed upward, enabling electrons to tunnel from occupied Au states (light blue color) through the hBN barrier into empty states in graphene (yellow color). Under negative bias, tunneling into unoccupied TMD states is a possible transport channel, as illustrated in Figure~\ref{rys:FIG1}c.
For positive bias ($V_{b}>0$) (Figure~\ref{rys:FIG1}d), the tunneling direction is reversed and electrons tunnel from occupied hybridized states of the TMD layers toward the Au electrode.

A resonance-like enhancement of the conductance occurs when the applied bias aligns with high-density-of-states regions of the heterostructure and allows tunneling between states with compatible energies and momenta. The measured differential conductance contains contributions from different regions of the Brillouin zone, weighted by their tunneling probabilities. We use the valley-resolved DOS calculated by DFT to assess which regions are consistent with the positions and sequence of the measured conductance features. A pronounced asymmetry between positive and negative bias can be observed, which originates from the asymmetric density of states of the Au electrode together with the band alignment across the Au-graphene-TMD stack. Since the TMD heterostructure is located outside the region of the strongest electric field in the tunnel barrier, the measured spectra predominantly reflect the intrinsic electronic structure of the heterostructure.

Here, the tunneling probability decreases drastically with distance, but the much larger DOS of the TMD balances out this additional distance. The calculated bilayer DOS provides a basis for interpreting the sequence and relative spacing of the conductance features. The calculations do not include graphene, as we neglect the weak, meV-scale hybridization between graphene and TMDs.
Table~S2 in the Supporting Information lists the measured bias positions and the corresponding DFT energies, compares the order and spacing of the features for each bias polarity, and discusses the main discrepancy on the negative-bias side.

\subsection{Transport measurements and band structure}

To identify the microscopic origin of the observed resonances, we compare the experimental tunneling spectra with DFT calculations of the electronic structure and density of states of the TMD bilayers. Figure~\ref{rys:FIG2}a presents the measured low-temperature (5 K) differential conductance spectrum of a WS$_{2}$/MoS$_{2}$ heterobilayer.The spectrum reveals multiple well-defined resonances across both bias polarities, allowing several extrema of the hybridized electronic structure to be resolved. These features can be qualitatively compared with the electronic density of states predicted by DFT calculations shown in Figure~S13 of the Supporting Information. The DFT results therefore provide a qualitative guide for assigning the experimentally observed tunneling features. In general, tunneling depends on both the energy and momentum of the initial and final states.

Notably, the electronic structure of TMD bilayers exhibits highly orbital-dependent interlayer hybridization. This coupling is remarkably strong at the $\Gamma$ point, whereas it remains virtually negligible at the K points as highlighted in the DFT-calculated hybridized band structure including spin-orbit coupling in Figure~\ref{rys:FIG2}b. 
On the positive-bias side, the first pronounced resonance appears at approximately +1.22\,V and can be assigned to the first $\Gamma$-derived valence-band state ($\Gamma_{\mathrm{V1}}$). The second feature near +1.32\,V is tentatively assigned to the K-valley valence-band maximum (K${\mathrm{v}}$), followed by another strong resonance around +1.93~V associated with the second $\Gamma$-derived valence-band state ($\Gamma_{\mathrm{V2}}$). A weaker shoulder at higher bias is attributed to the M$_{\mathrm{V}}$ (+2.54~V) valley contribution. 
The two prominent positive-bias resonances at $+1.22$~V and $+1.93$~V are separated by $0.71$~V. The calculated band structure and valley-resolved density of states support their assignment to interlayer-hybridized valence states near ($\Gamma$). This interpretation is consistent with the scanning tunneling spectroscopy results reported for WS$_{2}$/MoS$_{2}$ by Pielić et al.~\cite{Pielic2021}.

Additional extrema are observed on the negative-bias side. They are related to conduction-band valleys of the hybridized WS$_{2}$/MoS$_{2}$ structure. 
We assign the conductance features at approximately $-1.62$\,V, $-1.98$\,V, and $-2.26$\,V to states near Q$_{\mathrm{C}}$, M/2$_{\mathrm{C}}$, and $\Gamma_{\mathrm{C}}$, respectively. The shoulder near $-1.54$\,V is tentatively assigned to K$_{\mathrm{C}}$ because it lies close to the Q$_{\mathrm{C}}$ feature. The low amplitude of this shoulder is in agreement with the relatively low electronic density at the K-points due to the smaller mass compared to $\Gamma$.
The sequence and relative spacing of the measured conductance features are broadly consistent with those of the features in the calculated valley-resolved DOS. The assignments of the weak shoulders to (K$_{V}$) and (K$_{C}$) remain tentative because these shoulders lie close to stronger features.

To further clarify the microscopic origin of the observed resonances, Figure~\ref{rys:FIG2}c resolves the calculated DOS according to the main high-symmetry points of the Brillouin zone, $\Gamma$, M, K, and Q. For each point, the DOS was calculated by sampling a small region of momentum space around the corresponding valley. This decomposition reveals the contributions of different regions of the Brillouin zone to the total DOS at a given energy. In particular, pronounced DOS features associated with the $\Gamma$ point are observed in both the valence- and conduction-band energy ranges, consistent with the strong $\Gamma$-derived features identified in the experimental spectrum. On the conduction-band side, Figure~\ref{rys:FIG2}b identifies a higher-lying branch near $Q$, labeled $Q_{C2}$, between the calculated energies of $(M/2)_C$ and $\Gamma_C$. The valley-resolved DOS in Figure~\ref{rys:FIG2}c shows a weaker feature associated with this branch. In this bias interval, the two experimental features marked in Figure~\ref{rys:FIG2}a are assigned to $M/2_{C}$ and $\Gamma_{C}$. A separate $Q_{C2}$ feature is not resolved. An unresolved $Q_{C2}$ contribution could overlap with the less-negative-bias flank of the feature assigned to $\Gamma_C$, shifting its apparent maximum toward $M/2_{C}$. This could partly account for the smaller measured spacing of $0.28$~V compared with the calculated separation of $0.665$~eV (Table~S2). The calculated DOS further illustrates the sensitivity of the tunneling measurement to states beyond the optically prominent K-point, which exhibits only a comparably small DOS. The valley-resolved DOS thus provides a qualitative basis for assigning the experimentally observed tunneling resonances to electronic states originating from specific regions of the Brillouin zone.

\subsection{dI/dV temperature dependence}

\begin{figure}[b]
		\centering
		\includegraphics[width=.5\textwidth]{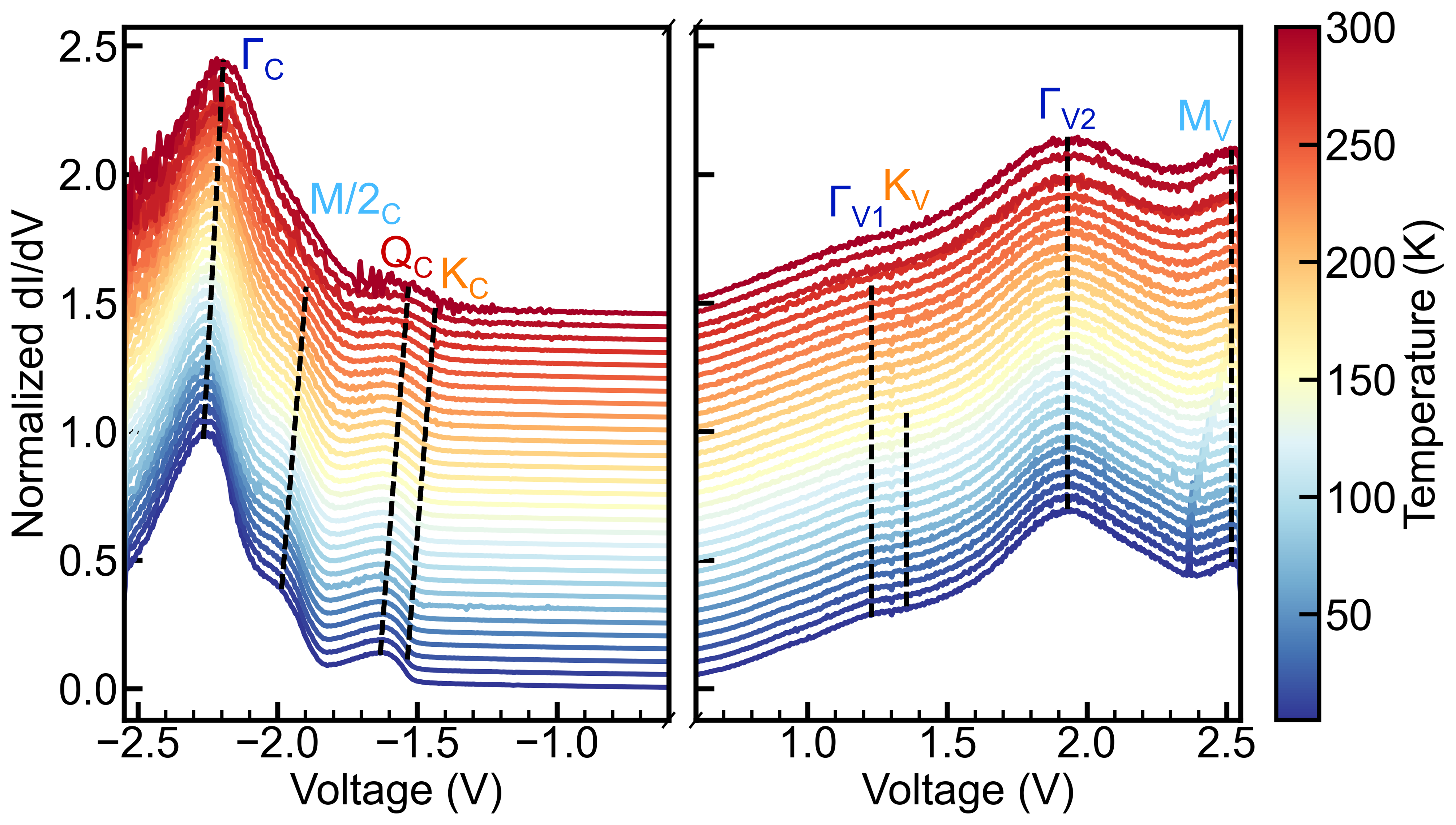}
		\caption{\textbf{Temperature dependence of the WS$_{2}$/MoS$_{2}$ heterobilayer.} Normalized $dI/dV$ as a function of the applied voltage for a WS$_{2}$/MoS$_{2}$ tunnel junction measured from 5\,K to 300\,K. The feature markers indicate reference bias positions in the 5\,K spectrum. The curves are vertically offset for clarity.}
\label{rys:FIG3}
\end{figure}

The temperature dependence of the differential conductance spectra for the WS$_{2}$/MoS$_{2}$ heterobilayer is presented in Figure~\ref{rys:FIG3}. The characteristic resonances associated with both valence- and conduction-band extrema remain clearly visible over a broad temperature range, confirming that they originate from intrinsic states of the hybridized heterobilayer rather than from localized defect states~\cite{Hill2016}.

At low temperatures, all previously identified extrema, including $\Gamma_{\mathrm{C}}$, M/2$_{\mathrm{C}}$, Q$_{\mathrm{C}}$, K$_{\mathrm{C}}$, $\Gamma_{\mathrm{V1}}$, K$_{\mathrm{V}}$, $\Gamma_{\mathrm{V2}}$, and M$_{\mathrm{v}}$, are well resolved in the normalized dI/dV spectra. With increasing temperature, the resonances gradually broaden and decrease in amplitude due to thermal activation of phonon scattering. As the temperature increases, the conductance feature assigned to $M/2_{C}$ and the shoulder tentatively assigned to $K_{V}$ become less well resolved in Figure~\ref{rys:FIG3}.

\begin{figure*}
 		\centering
 		\includegraphics[width=.99\textwidth]{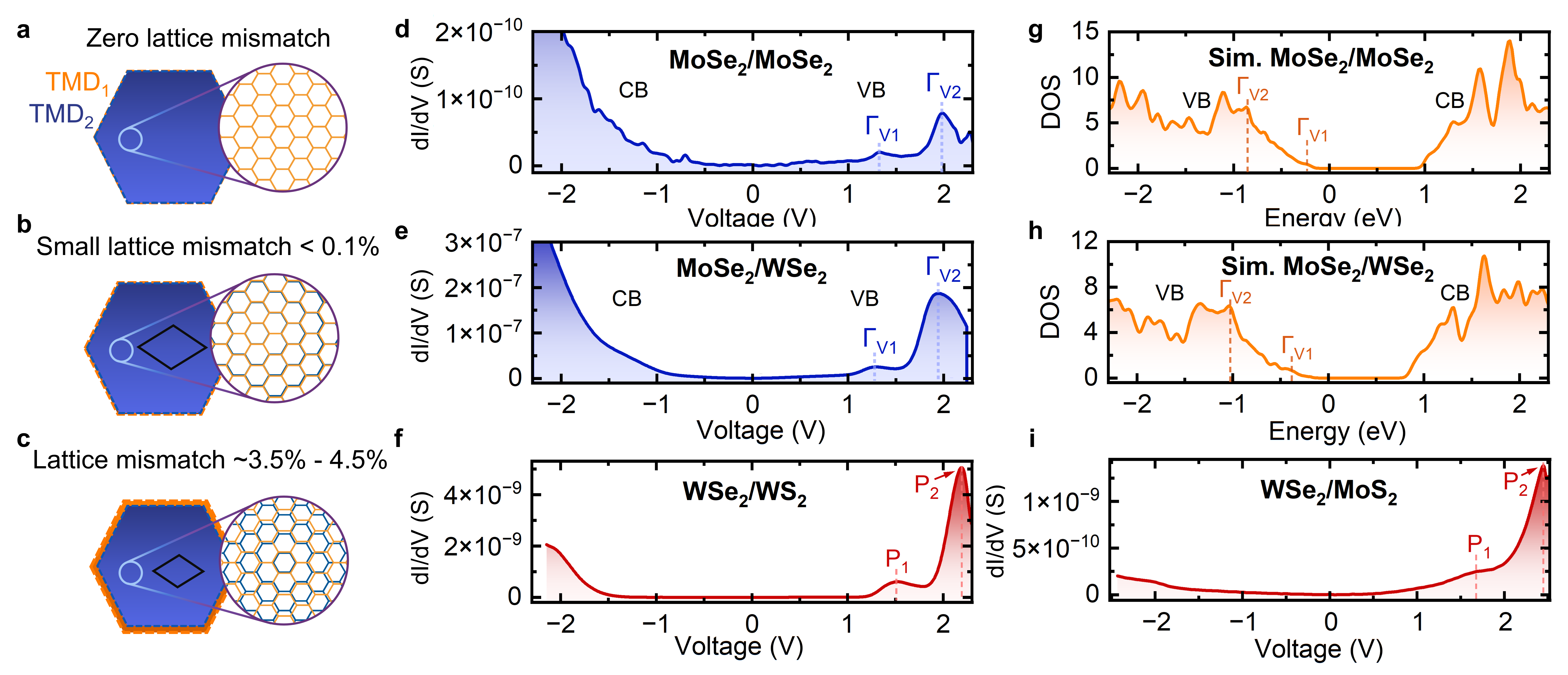}
 		\caption {\textbf{Van der Waals tunneling spectroscopy of TMD bilayers with different nominal lattice mismatches.} (a)-(c) Schematic views of the MoSe$_{2}$/MoSe$_{2}$ homobilayer with zero nominal lattice mismatch, the MoSe$_{2}$/WSe$_{2}$ heterobilayer with small nominal lattice mismatch, and representative heterobilayers with larger nominal lattice mismatch, respectively. The black outlines are schematic guides to the approximate moiré unit cells at low twist-angle. (d,e) Room-temperature differential conductance spectra of the MoSe$_{2}$/MoSe$_{2}$ homobilayer and the MoSe$_{2}$/WSe$_{2}$ heterobilayer, respectively. Parts of the traces extend beyond the displayed conductance range. The two positive-bias resonances are marked in each spectrum. Parts of the negative-bias conductance traces in panels (d) and (e) extend above the displayed vertical range.(g,h) Corresponding DFT-calculated density of states (DOS). The labels $\Gamma_{V1}$ and $\Gamma_{V2}$ mark the calculated valence-band features used for comparison with the two positive-bias resonances in panels (d) and (e), respectively. (f,i) Room-temperature differential conductance spectra of the WSe$_{2}$/WS$_{2}$ and WSe$_{2}$/MoS$_{2}$ heterobilayers, respectively.}
 \label{rys:FIG4}
 \end{figure*}

A weak temperature-dependent shift of several resonances is also observed, predominantly on the negative-bias side. Such behavior is consistent with the known temperature dependence of the electronic band structure of TMDs, arising from electron–phonon interactions and thermal lattice expansion. These effects lead to band-edge renormalization, commonly described by the Varshni relation, and have been widely reported in optical studies of TMD materials~\cite{Varshni1967,Tonndorf2013,MolinaSnchez2015}. Since the tunneling resonances directly probe extrema of the electronic DOS, the observed shifts represent an electrical signature of the same band structure renormalization.

The resonance broadening originates from both thermal broadening of the Fermi–Dirac distribution and enhanced electron–phonon scattering at elevated temperatures, which widens the DOS features~\cite{Selig2016,Christiansen2017,Raja2017}. Additional contributions may arise from thermally-induced fluctuations of the local electrostatic environment and interlayer coupling.

Importantly, the $\Gamma$-derived resonances remain visible up to nearly room temperature. This robustness is consistent with the DFT calculations, which predict relatively flat hybridized $\Gamma$ bands producing pronounced DOS maxima. Consequently, these states generate strong tunneling signatures that survive thermal broadening more effectively than the more dispersive K-, Q-, and M-derived states. In addition, the temperature-induced energy shift from 5~K to room temperature amounts to 62~mV for the $\Gamma_{C}$ resonance, compared to only 36~mV for the Q$_{C}$ resonance, further highlighting the distinct thermal evolution of these electronic states.

A weak additional resonance is observed near $+2.367$~V at 5~K. Its peak position shifts to approximately $+2.542$~V at 190~K, corresponding to an increase in bias of about $175$~mV. Possible explanations include defect-assisted tunneling and fluctuations of the local electrostatic potential. Overall, the principal tunneling resonances remain visible up to room temperature, showing that van der Waals tunneling spectroscopy can probe electronic states in TMD bilayers over a broad temperature range.

\subsection{Other material combinations}

In the following we demonstrate that tunneling spectroscopy is applicable to a wide range of 2D material combinations. Figure~\ref{rys:FIG4} shows room temperature dI/dV measurements across a wide range of TMD \sout{heterobilayers}\textcolor{red}{bilayers}. Although thermal broadening reduces the spectral resolution compared to low-temperature measurements, pronounced conductance extrema are still visible in all investigated systems. 

Figures~\ref{rys:FIG4}a--c illustrate the nominal lattice mismatch of the material combinations studied. The MoSe$_{2}$/MoSe$_{2}$ homobilayer has zero nominal lattice mismatch. The nominal mismatch is below 0.1\% for the MoSe$_{2}$/WSe$_{2}$ heterobilayer and approximately 3.5-4.5\% for the WS$_{2}$/WSe$_{2}$ and MoS$_{2}$/WSe$_{2}$ heterobilayers. All four bilayers exhibit pronounced conductance features at positive bias.

For the MoSe$_{2}$/MoSe$_{2}$ homobilayer and the MoSe$_{2}$/WSe$_{2}$ heterobilayer (Figure~\ref{rys:FIG4}d,e), the room-temperature spectra show two well-resolved resonances in each configuration. The resonances occur at $+1.32$ and $+1.98$~V in MoSe$_{2}$/MoSe$_{2}$ and at $+1.28$ and $+1.94$~V in MoSe$_{2}$/WSe$_{2}$. The bias separation is 0.66~V in both bilayers. The corresponding valence-band maxima in the $\Gamma$-region DOS are separated by 0.626~eV for MoSe$_{2}$/MoSe$_{2}$
and 0.631~eV for MoSe$_{2}$/WSe$_{2}$ (Figure~S15 and Table~S4 of the Supporting Information). The similarity between the measured bias separations and the calculated energy separations supports the assignment of these resonances to $\Gamma$-derived valence states. Strong interlayer hybridization at $\Gamma$ is consistent with the significant out-of-plane orbital character of the chalcogen $p$ states~\cite{RuizTijerina2019,Terrones2013,Debbichi2014}.
Theoretical studies of twisted TMD homobilayers have shown that structural relaxation can modify the moir\'e electronic band structure~\cite{Zhang2021}.

The room-temperature $dI/dV$ spectra of the WS$_{2}$/WSe$_{2}$ and MoS$_{2}$/WSe$_{2}$ heterobilayers (Figure~\ref{rys:FIG4}f,i) each show two prominent positive-bias features, $P_{1}$ and $P_{2}$. In WS$_{2}$/WSe$_{2}$, $P_{1}$ and $P_{2}$ occur at $+1.51$ and $+2.19$~V, respectively, with a separation of 0.68~V. In MoS$_{2}$/WSe$_{2}$, they occur at $+1.66$ and $+2.44$~V, respectively, with a separation of 0.78~V. These separations are comparable to the 0.66~V measured in both MoSe$_{2}$/MoSe$_{2}$ and MoSe$_{2}$/WSe$_{2}$. This similarity suggests that the features may be associated with $\Gamma$-derived valence states. The assignment remains tentative for both heterobilayers because corresponding DFT calculations are unavailable.

The bilayers compared in Figure~\ref{rys:FIG4} differ in both material composition and nominal lattice mismatch. Scanning tunneling spectroscopy has revealed spatial variations in the local electronic structure across moir\'e unit cells in TMD \sout{heterobilayers}\textcolor{red}{bilayers}~\cite{Shabani2021,Nieken2022}. These variations contribute to the broadening of conductance features of our approach, which measures a large spatial area. Therefore, we do not expect a drastic change with twist angle or stacking configuration, as different local stacking orders are averaged. Because $\Gamma$ lies at the center of the Brillouin zone, an in-plane rotation preserves its position in momentum space. In a resonant tunneling junction with two few-layer WSe$_{2}$ electrodes separated by hBN, the bias positions of the $\Gamma$-related hole resonances were found to be nearly independent of the relative rotation of the electrodes~\cite{Kinoshita2023}. The comparison across material combinations and moiré periods in Figure~\ref{rys:FIG4} does not exclude changes with twist angle and stacking configuration of the measured resonance spacings and linewidths within a given bilayer system.
Room-temperature $I$-$V$ characteristics for additional TMD configurations are shown in Figure~S2 of the Supporting Information.

As a control for the effect of adding a second TMD layer, we compared a MoSe$_{2}$-only junction with a MoSe$_{2}$/MoS$_{2}$ junction on the same stack. The two junctions share the same MoSe$_{2}$ monolayer and hBN tunnel-barrier flake (Figure~S3). At 295~K, the MoSe$_{2}$-only junction exhibits a peak at $+1.89$~V. The MoSe$_{2}$/MoS$_{2}$ junction exhibits conductance features near $-1.63$~V and $+2.15$~V that are not resolved at the corresponding biases in the monolayer reference. In the heterobilayer junction, MoS$_{2}$ is also the layer adjacent to graphene, so changes in the graphene-TMD interface may contribute to the spectral differences.

\subsection{Electroluminescence from the tunneling structure}

 \begin{figure*}[t]
 		\centering
 		\includegraphics[width=.99\textwidth]{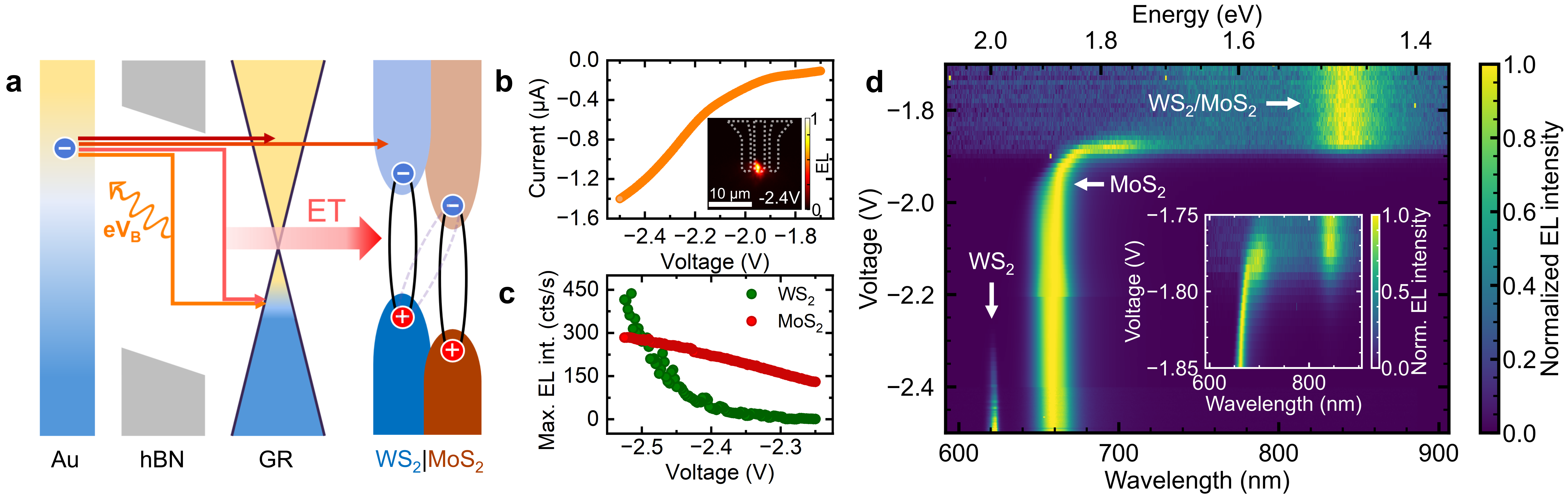}
 		\caption {\textbf{Light emission from the WS$_{2}$/MoS$_{2}$ tunneling structure.} (a) \sout{Schematic diagram illustrating exciton generation via energy transfer (ET) from a tunneling electron to excitons in the TMD layers.} \textcolor{red}{Schematic illustration of a possible excitation pathway involving energy transfer (ET) from tunneling electrons to excitons in the TMD layers.} (b) Current–voltage characteristic obtained from the electroluminescence measurements. Inset: Real-space image of light emitted from the device at -2.4 V. (c) Maximum electroluminescence (EL) intensity as a function of the applied voltage for the two characteristic excitonic peaks of WS$_{2}$ and MoS$_{2}$. (d) Normalized electroluminescence intensity map \sout{dor} \textcolor{red}{for} the WS$_{2}$/MoS$_{2}$ device measured under negative bias. Inset: zoomed-in view of the EL response in the voltage range from -1.85 V to -1.75 V.}
 \label{rys:FIG5}
 \end{figure*}

In addition to tunneling spectroscopy, the investigated WS$_{2}$/MoS$_{2}$ heterostructure emits light at sufficiently large negative bias, demonstrating that the same device architecture can simultaneously probe electronic resonances and support radiative recombination processes. The emergence of electroluminescence is closely correlated with the increase of tunneling current, indicating that tunneling electrons efficiently couple to excitonic states in the TMD heterobilayer. Figure~\ref{rys:FIG5} summarizes the electroluminescence (EL) response of the device and its relation to the tunneling transport characteristics.

The mechanism responsible for light generation is illustrated schematically in Figure~\ref{rys:FIG5}a. Electrons tunneling through the Au/hBN/graphene junction couple to the WS$_{2}$/MoS$_{2}$ layers via an energy-transfer (ET) process, resulting in exciton formation and subsequent radiative recombination~\cite{Wang2023,Dorey2025,Ziegler2025}. The emitted light is spatially localized within the active region of the heterostructure, as confirmed by the real-space electroluminescence maps shown as inset in Figure~\ref{rys:FIG5}b. The strong confinement of the signal within the junction area demonstrates that the emission originates directly from the coupled tunneling junction.

The EL intensity closely follows the current-voltage characteristic shown in Figure~\ref{rys:FIG5}b, demonstrating that exciton generation is directly linked to the tunneling current. Remarkably, clear light emission is observed despite the relatively thick hBN tunnel barrier ($\sim$3.5\,nm).

The corresponding voltage-dependent electroluminescence spectra are shown in Figure~\ref{rys:FIG5}d. The inset of Figure~\ref{rys:FIG5}d provides a magnified view of the bias range between $-1.85$ and $-1.75$~V, highlighting the coexistence of two emission bands, one in the 650--700\,nm spectral range and the other centered near 840\,nm. Under negative bias, three emission bands are observed, centered near 620\,nm (2.00~eV), 658\,nm (1.88~eV) and 840\,nm (1.48~eV). Representative spectra before normalization are shown on a common intensity scale in Figure~S17. The higher-energy peak around 620\,nm is consistent with excitonic emission from the WS$_{2}$ monolayer, while the lower-energy emission (658\,nm) originates from MoS$_{2}$ excitons. The large broadening of the latter is attributed to interlayer excitonic transitions enabled by the hybridized electronic structure of the heterobilayer. The intensity of both peaks increases with increasing bias, whereas their spectral positions remain nearly unchanged, indicating that the applied voltage primarily controls the exciton generation rate rather than the energies of the emitting states. The maximum intensity of the WS$_{2}$ excitonic emission depends non-linearly on the applied negative bias, whereas the MoS$_{2}$ emission increases approximately linearly (Figure~\ref{rys:FIG5}c). This behavior may reflect bias-dependent carrier transfer and redistribution within the MoS$_{2}$/WS$_{2}$ heterobilayer, as well as the increasing contribution of interlayer exciton formation, which competes with intralayer radiative recombination in the WS$_{2}$ monolayer. The broad emission band centered near 840\,nm is likely associated with the formation and radiative recombination of interlayer excitons in the WS$_{2}$/MoS$_{2}$ heterobilayer.

A pronounced bias asymmetry is observed. While negative bias produces strong electroluminescence with two distinct emission bands, only weak emission is detected under positive bias Figure~S18 of the Supporting Information. In this regime, a single broad feature centered near 640\,nm (1.94~eV) is visible, but only at biases of approximately 2.3–2.4\,V.
We attribute the observed electroluminescence to energy transfer from tunneling electrons to excitons in the TMD, although we cannot exclude carrier injection into the TMD followed by radiative recombination. This observation is consistent with the strong asymmetry of the differential conductance spectra, which indicates that opposite bias polarities probe different regions of the hybridized electronic structure. Consequently, distinct tunneling pathways may lead to different excitation efficiencies and radiative recombination channels.

The coexistence of pronounced tunneling resonances and electrically driven light emission within the same device architecture demonstrates that van der Waals tunnel junctions can simultaneously probe the electronic structure and excite optical transitions in TMD heterobilayers, providing complementary insight into the hybridized electronic and excitonic states of these systems.

\subsection{Conclusions}

In this work, we establish van der Waals tunneling spectroscopy as probe for the electronic structure of TMD bilayers. Using vertical Au/hBN/graphene tunnel junctions, we resolved multiple features in the differential conductance spectra and compared them with first-principles calculations.

For WS$_{2}$/MoS$_{2}$, comparison of the sequence and relative spacing of the measured features with the calculated band structure and valley-resolved density of states supports assignments to states near $\Gamma$, $K$, $M$, and $Q$. In particular, the two prominent positive-bias resonances are consistent with interlayer hybridization of valence states near $\Gamma$. The dominant conductance features remain visible up to room temperature.

Measurements across TMD bilayers with different nominal lattice mismatches reveal conductance features in several material combinations. Where calculated band structures are available, they support assignments of selected resonances to $\Gamma$-derived states. For WSe$_{2}$/WS$_{2}$ and WSe$_{2}$/MoS$_2$, the proposed $\Gamma$-derived assignments remain tentative.

Finally, we observed electroluminescence in the same WS$_{2}$/MoS$_{2}$ junction used for tunneling spectroscopy. This combination provides complementary information on electronic states and excitonic emission within a single device. The ability to resolve conductance resonances associated with bilayer electronic states in both lattice-matched and moir\'e heterostructures opens new opportunities for studying interlayer coupling, emergent moir\'e electronic phases, and optoelectronic phenomena in engineered van der Waals quantum materials.

\bibliographystyle{naturemag}
\bibliography{bibliography}

\section{Methods}

\subsection{Devices fabrication}
Thin flakes of TMDs (MoS$_{2}$, MoSe$_{2}$, WS$_{2}$, WSe$_{2}$) (HQ Graphene), graphite (NGS trading), and hBN (National Institute for Materials Science, Japan) were mechanically exfoliated from bulk crystals onto pre-activated Si/SiO$_{2}$ substrates in air. The thickness of the crystals was verified using an optical microscope based on layer optical contrast. Thin tunneling hBN layers ($\pm$3–4\,nm) were further characterized using AFM (atomic force microscopy).
In an argon-filled glovebox, thin films and monolayer crystals were transferred using a dry pick-up method with a polydimethylsiloxane (PDMS) stamp coated with a thin polycarbonate (PC) layer. First, an hBN layer ($\sim$40–50\,nm) was picked up, \sout{followed by two TMD monolayers with the twist angle controlled to 0$^{\circ}$ $\pm$ 1$^{\circ}$; subsequently, graphene and tunneling hBN were transferred.}
\textcolor{red}{followed by the TMD layers. For the assembled heterobilayers, we aligned straight edges of the two monolayer flakes under an optical microscope before pickup. The nominal relative edge angle was $0^{\circ}$, with an estimated alignment precision of $< 1^{\circ}$ based on visual inspection. The rotation stage had a nominal angular setting accuracy of $\pm 0.1^{\circ}$. The MoSe$_{2}$ homobilayer was mechanically exfoliated from a bulk crystal and picked up as an intact bilayer. Subsequently, graphene and tunneling hBN were transferred.}
In the final step, the heterostructure was transferred onto prefabricated Au (50\,nm)/Ti (5\,nm) electrodes on a glass substrate. The PC film was dissolved in chloroform and isopropanol. 

\subsection{Optical and electrical measurements}

Optical measurements at room temperature are conducted using a Nikon TE300 inverted microscope under ambient conditions. The emitted light is collected using a x50 objective (numerical aperture = 0.82) and analyzed with an Andor iXon Ultra camera and a Princeton Instruments Acton SpectraPro 300i spectrometer.
Electrical measurements at room temperature were performed using a Keithley 2602B source meter. The sample electrodes were either wire-bonded to the sample holder or contacted directly using a probe station.

Electrical and optical measurements at 5 K, as well as temperature-dependent measurements in the range from 5 to 300 K, were performed in a closed-cycle cryostat (Attodry 800). Electrical characteristics were measured using a Keithley 6482 ammeter, which also served as the bias source. The electroluminescence was either recorded directly using an electron-multiplying CCD camera (Andor iXon 897) or spectrally analyzed with an Andor SR303 spectrometer coupled to a CCD camera (Andor iDus 416).

The differential conductance was obtained by numerical differentiation of the measured current–voltage characteristics. Details of the smoothing and normalization procedures are provided in the Supporting Information.

\subsection{First-principles calculations}

First-principles calculations were performed within the framework of density functional theory (DFT), as implemented in the Vienna Ab initio Simulation Package (VASP) \cite{vasp}. The projector augmented-wave (PAW) method was employed to describe the core–valence electron interactions, the exchange–correlation functional was treated within the generalized gradient approximation (GGA) as parameterized by Perdew, Burke, and Ernzerhof (PBE) \cite{pbe}, while van der Waals interactions were accounted for through Grimme's DFT-D3 dispersion correction \cite{grimme}. A plane-wave kinetic energy cutoff of 850 eV was used in all calculations. A vacuum layer of 15 $\AA$ was included along the out-of-plane direction to eliminate spurious interactions between periodic images. The two-dimensional Brillouin zone was sampled with a $\Gamma$-centered 21 $\times$ 21 $\times$ 1 k-point mesh throughout.

All structure investigations started with a geometry optimization step executed without spin–orbit coupling based on a conjugate-gradient algorithm, in which both the lattice parameters and atomic positions were fully relaxed until the residual force on each atom did not exceed 0.01 eV/$\AA$ and the error in the electronic self-consistency loop converged below 10$^{-8}$ eV. Gaussian smearing with a width of 0.01 eV was applied to the electronic occupations during relaxation. With optimized structures as inputs, self-consistent field (SCF) calculations including spin–orbit coupling (SOC) were then performed to obtain the converged charge density, with the total energy converged to within 10$^{-10}$ eV. The electronic band structure was subsequently computed non-self-consistently from this charge density along the high-symmetry path $\Gamma$–M–K–$\Gamma$ of the Brillouin zone. To resolve the layer character of the electronic states, the wavefunctions were projected onto spherical harmonics within the PAW spheres, and the site-resolved spectral weights were summed over the atoms constituting each individual layer. The valley-resolved density-of-states (DOS) was obtained by sampling a 20$\times$20 k-point path within a circle of radius 0.1, in fractional coordinates of the reciprocal lattice vectors, centered at the high-symmetry points of each valley (K, $\Gamma$, M, and Q, where Q denotes the point located midway along the $\Gamma$–K line).

	\bigskip
	
\noindent {\bf\large Acknowledgments}\\
\noindent Research at the Photonics Laboratory was supported by the Swiss National Science Foundation (grant 200021\textunderscore227862) and the ETH Grant SYNEMA ETH-15 19-1. M.L. acknowledges support by the Swiss National Science Foundation (SNSF) under grant no.209358 (QuaTrEx) and grant no.205602 (NCCR MARVEL), and by the Platform for Advanced Scientific Computing in Switzerland (BoostQT).
This work was supported by the Swiss National Supercomputing Center (CSCS) under project lp82.
K.Ł.-M. and J.D.Z acknowledge financial support from the ETH Zürich Postdoctoral Fellowship program. \textcolor{red}{J.D.Z acknowledges funding by the Carl Zeiss foundation through the project QPhoton.}
K.W. and T.T. acknowledge support from the CREST (JPMJCR24A5), JST and World Premier International Research Center Initiative (WPI), MEXT, Japan.

\end{document}